\documentclass[11pt]{article}
\usepackage[margin=1in]{geometry}
\usepackage{amsmath,amssymb,amsthm}
\usepackage{booktabs}
\usepackage{cite}
\usepackage[hidelinks]{hyperref}
\usepackage{microtype}
\usepackage{graphicx}
\usepackage[labelformat=parens,labelsep=space,font=small]{subcaption}
\usepackage[title]{appendix}
\usepackage[section]{placeins}
\usepackage[skip=6pt]{caption}

\newtheorem{proposition}{Proposition}
\newtheorem{remark}{Remark}

\begin{document}

\newcommand{\aff}[1]{\textsuperscript{\,#1}}
\newcommand{\supcomma}{{\fontsize{4.5pt}{4.5pt}\selectfont,}}
\begin{center}
{\Large\bfseries\linespread{1.25}\selectfont
A Reflection-Aware Cram\'er--Rao Bound for\\
Phase-Shifted Sinusoidal Structured Light\par}
\vspace{1.6em}
{\large Jay Jeon\aff{a\kern0.06em\supcomma\kern0.06em b}\hspace{2.2em}Changsoo Je\aff{a\kern0.06em\supcomma\kern0.06em$*$}\par}
\vspace{1.0em}
{\small
\aff{a}\,Qtairo Inc., Seoul 08023, Republic of Korea\\[0.2em]
\aff{b}\,Yongsan International School of Seoul, Seoul 04347, Republic of Korea\par}
\vspace{0.9em}
{\footnotesize
\textsuperscript{$*$}\,Corresponding author.\\[0.2em]
E-mail addresses: \href{mailto:vision@sogang.ac.kr}{vision@sogang.ac.kr} (C.~Je),
\href{mailto:jayjeon2009@gmail.com}{jayjeon2009@gmail.com} (J.~Jeon)\\[0.2em]
ORCID: \href{https://orcid.org/0000-0001-6153-6528}{orcid.org/0000-0001-6153-6528} (C.~Je)

ORCID: \href{https://orcid.org/0009-0008-4345-9942}{orcid.org/0009-0008-4345-9942} (J.~Jeon)
\par}

\end{center}
\vspace{0.2em}

\begin{abstract}
Phase-shifted sinusoidal structured light is widely used for three-dimensional shape measurement, but phase estimation accuracy is limited by camera noise, digital quantization, sensor saturation, and surface reflections. We develop a theoretical framework based on Fisher information and the Cramér–Rao bound to analyze these effects under Poisson–Gaussian noise and the dichromatic reflection model. The analysis distinguishes body reflection, which carries the projected fringe modulation under the assumed imaging model, from fringe-free interface reflection, which contributes only background brightness. We show that quantization imposes a finite phase-error floor and that fringe-free interface reflection does not increase this floor unless saturation occurs. Simulations under the assumed observation model agree with the predicted quantization-limited error to within one percent. These results characterize key limits on phase estimation and provide guidance for structured-light system design.
\end{abstract}


\section{Introduction}

In phase-shifted sinusoidal structured light a projector casts $N$ shifted copies of a sinusoidal fringe pattern onto a scene, a
camera records each one, and the phase of the fringe is recovered independently at every
pixel~\cite{srinivasan1984,zuo2018,geng2011}. Triangulation then turns phase into depth, and because depth is a smooth
function of phase, the depth error at a pixel is the phase error times a geometric factor. Accuracy is therefore limited,
pixel by pixel, by how well the phase can be estimated.

The Cram\'er--Rao bound~\cite{cramer1946,rao1945,kay1993} answers that question for locally unbiased estimators once the
probability model of the recorded intensities is written down. For phase stepping the textbook result is
$\mathrm{Var}(\hat\phi)\ge 2\sigma^2/(NB^2)$, where $B$ is the fringe amplitude and $\sigma^2$ the noise variance. That
result assumes additive noise of fixed variance, which real cameras do not have: the noise variance of a CMOS or CCD
pixel grows with the signal~\cite{healey1994,foi2008,emva1288}, every sample is rounded by the
converter~\cite{widrow1996,gray1998}, and bright pixels clip at the top of the range, so their values carry less
information than the formula assumes. The light a surface returns is also the sum of a body reflection that carries the
projected fringes and an interface reflection~\cite{shafer1985} that on most set-ups mainly returns ambient or key light
and so adds a steady offset.

This paper puts all four effects into one Fisher-information expression for the fringe phase. Each ingredient is standard
on its own; our work is to combine them and to work out what follows from the combination. Our
contributions are:
\begin{enumerate}
\item a Fisher-information expression for $N$-step phase shifting in which the dichromatic split is carried through to the
 bound, separating the parts of the reflection that change the fringe amplitude $B$ from those that only change the
 background $C$;
\item an explicit quantization term in the same variance as sensor noise, which turns the error of a noise-free
 acquisition into a finite floor that can be predicted and tested (Proposition~\ref{prop:floor});
\item a closed-form censoring efficiency $\kappa(z)$ for saturation, derived in Appendix~\ref{app:kappa}, together with a
 statement of where it must not be used (Remark~\ref{rem:kappa});
\item a proof that fringe-free interface reflection leaves the quantization-limited bound unchanged
 (Proposition~\ref{prop:Rs}), with basic simulation results.
\end{enumerate}

Section~\ref{sec:related} reviews related work, Sections~\ref{sec:model} and~\ref{sec:fisher} set out the model and
derive the bound, Section~\ref{sec:consequences} states its consequences and Section~\ref{sec:sim} tests them in
simulation. Sections~\ref{sec:discussion}--\ref{sec:conclusion} cover design implications, limitations and conclusions;
derivations and simulation details are in the appendices.

\section{Related work}\label{sec:related}

\paragraph{Phase-shifting profilometry.}
Phase-measuring profilometry with sinusoidal fringes was introduced for diffuse objects by Srinivasan et al.~\cite{srinivasan1984}, building on phase-shifting interferometry~\cite{bruning1974}, whose techniques Creath later reviewed~\cite{creath1988}. Fourier-transform
fringe analysis offers a single-image alternative~\cite{takeda1982}. Reviews of structured-light patterns and fringe
projection cover coding strategies, calibration and applications~\cite{salvi2010,geng2011,gorthi2010,zuo2018,zhang2018}.
Colour-stripe patterns are another route to fast, even single-shot, acquisition~\cite{je2004,lee2007,je2012}, and have
been extended to several projectors~\cite{je2013mp}, to active stereo for dynamic shape~\cite{jang2013} and to
single-frame, high-resolution range sensing~\cite{je2022}. We consider phase-shifted sinusoidal fringes, whose phase is
recovered at each pixel from the $N$ samples by the arctangent estimator.

\paragraph{Error analysis of phase-stepping algorithms.}
The systematic errors of phase-shifting algorithms, such as inaccurate phase shifts and extraneous fringes, were
analysed early by Schwider et al.~\cite{schwider1983}, and algorithm design has since been framed through sampling
windows~\cite{degroot1995} and characteristic polynomials~\cite{surrel1996}. For random errors, Brophy studied the effect of
correlated intensity noise on the computed phase~\cite{brophy1990}, Surrel used characteristic polynomials to compare the
effect of additive noise on many algorithms~\cite{surrel1997}, and Zhao and Surrel applied the same tools to the
quantization of fringe intensity~\cite{zhao1997}. Rathjen derived the probability density of the phase error under
additive Gaussian noise and showed that at low signal-to-noise ratio the error is not normally distributed, so
ordinary error propagation misses part of its behaviour~\cite{rathjen1995}; the underlying distribution of the phase
of a sinusoid in Gaussian noise goes back to Rice~\cite{rice1944}. Je and Park analysed the probability of the intensity,
the phase and the intermediate values in sinusoidal structured light, and found that adjusting the probability of the
phase is the most effective of these for linear phase estimation~\cite{je2021}. Li et al.\ traced temporal sensor noise
through two-frequency phase measuring profilometry~\cite{li2003}, and Hack and Burke gathered these results into a
general uncertainty framework for linear phase-stepping algorithms~\cite{hackburke2011}. Each of these studies treats one
error source at a time, usually additive noise of fixed variance; none combines shot noise, quantization, saturation and
the body/interface split of reflectance in one bound.

\paragraph{Estimation bounds.}
The Cram\'er--Rao bound~\cite{cramer1946,rao1945} limits the variance of any unbiased estimator by the inverse Fisher
information; the form we use for a Gaussian observation whose mean and variance both depend on the parameter is standard
in signal processing~\cite{kay1993}. For phase-shifting interferometry, Chen and Zhu set out a framework that compares
algorithms with the Cram\'er--Rao bound in the shot-noise-limited case~\cite{chen2018}. In structured light, Mirdehghan
et al.\ derive, within a maximum-likelihood framework, an objective that optimizes pattern sequences for the expected rate
of correspondence errors~\cite{mirdehghan2018}. Neither gives a closed-form bound that separates the reflectance
components or includes quantization and censoring.

\paragraph{Sensor noise and quantization.}
Signal-dependent camera noise is commonly modelled as Poisson shot noise plus Gaussian read noise, a model used for
radiometric calibration~\cite{healey1994}, noise estimation from single raw images~\cite{foi2008} and the EMVA~1288 characterization
standard~\cite{emva1288}. The statistical theory of quantization, including the conditions under which rounding error is
uniform with variance $\Delta^2/12$ and independent of the signal, is due to Widrow~\cite{widrow1956} and Widrow et al.~\cite{widrow1996}, and is reviewed by Gray and Neuhoff~\cite{gray1998}.

\paragraph{Saturation and censoring.}
In fringe projection, saturation is usually handled at acquisition, by fusing captures taken at several
exposures~\cite{zhang2009} or by replacing saturated samples with those of inverted fringe patterns~\cite{jiang2016}; Chen and Zhang showed that
for digitally phase-shifted fringes, a number of steps matched to the fringe period recovers the phase accurately even
when the fringes are saturated~\cite{chenzhang2016}. In statistics, an observation with a hard ceiling is a right-censored variable. Tobin
introduced censored regression~\cite{tobin1958}, and the maximum-likelihood theory of censored and truncated normal models
is well developed~\cite{amemiya1973}. We are not aware of earlier work that uses censoring to give a closed-form loss of
Fisher information for phase-shifting measurement.

\paragraph{Reflectance.}
The dichromatic reflection model splits reflected light into the body component and the interface component~\cite{shafer1985,klinker1988}, and the two components can be separated from a single image, for example with the
body-reflection-essence model of Je and Park~\cite{je2015}. In structured light, the effect of non-ideal reflection has mainly been studied as
a source of bias from global illumination and interreflection~\cite{nayar2006,gupta2011}. We are not aware of earlier work
that carries the dichromatic split into a Fisher-information bound for phase shifting.

\section{Observation model}\label{sec:model}

Table~\ref{tab:notation} collects the notation.

\begin{table}[!tb]
\centering\small
\caption{Notation.}
\label{tab:notation}
\begin{tabular}{ll}
\toprule
symbol & meaning\\
\midrule
$N$, $k$, $\delta_k$ & number of phase steps, step index, phase shift $2\pi k/N$\\
$\phi$, $\hat\phi$, $\varepsilon$ & true and estimated fringe phase; phase error $\varepsilon=\operatorname{wrap}(\hat\phi-\phi)$\\
$S$, $K$ & sine and cosine sums of the phase estimator\\
$\mu_k$, $I_k$ & noise-free and recorded intensity of step $k$, in digital numbers (DN)\\
$C$, $B$ & background level and fringe amplitude (DN)\\
$R_b$, $R_s$ & body and interface reflectance\\
$P$, $L_s$, $A$ & projector light, light returned by interface reflection, ambient light\\
$m$, $H(\Omega)$ & pattern modulation depth; optical MTF at fringe frequency $\Omega$\\
$\sigma_r^2$, $g$ & read-noise variance; shot-noise gain\\
$\Delta$, $q_k$, $I_{\max}$ & converter step; rounding error of step $k$; saturation ceiling\\
$\sigma_k^2$, $\bar\sigma^2$, $\bar\sigma^2_{\rm eff}$ & noise variance of step $k$; its mean over the steps; effective variance\\
$\rho$, SNR & fringe signal-to-noise ratio $\sqrt{N/2}\,B/\sigma$; per-sample ratio $B/\sigma$\\
$z_k$, $\kappa(z)$, $\bar\kappa$ & distance to the ceiling in noise units; censoring efficiency; its mean over the steps\\
$\psi$, $\Phi$ & standard normal density and distribution function\\
$\mathcal I_\phi$, $\mathcal I_k$ & Fisher information about $\phi$, total and from step $k$\\
$d$ & depth\\
\bottomrule
\end{tabular}
\end{table}

\subsection{Fringe intensities}
An $N$-step acquisition projects fringes shifted by
\begin{equation}
\delta_k=\frac{2\pi k}{N},\qquad k=0,\dots,N-1 .
\end{equation}
At a given pixel the noise-free intensity of capture $k$ is
\begin{equation}
\mu_k(\phi)=C+B\cos(\phi+\delta_k),\label{eq:mu}
\end{equation}
where $\phi$ is the unknown fringe phase, $C$ is the background (mean) level and $B$ is the fringe amplitude.

\subsection{Dichromatic reflectance}
Following the dichromatic model~\cite{shafer1985,je2015}, a surface returns light by body reflection, with coefficient $R_b$, and
by interface reflection, with coefficient $R_s$. Writing $P$ for the projector light reaching the point, $L_s$ for the light
that reaches the camera by interface reflection, $A$ for ambient light, $m$ for the modulation depth of the projected
pattern and $H(\Omega)$ for the combined modulation transfer function of the optics at the fringe frequency $\Omega$,
\begin{align}
C&=R_b\,P+R_s\,L_s+A,\label{eq:C}\\
B&=R_b\,P\,m\,H(\Omega).\label{eq:B}
\end{align}
Only light whose intensity varies in accordance with the projected sinusoidal pattern contributes to the modulation amplitude $B$.
Under the assumed imaging model, body reflection preserves the pattern's spatial modulation, although its amplitude may be attenuated by surface reflectance, geometric effects, and the imaging system.
Interface reflection is modelled as returning light that
does not follow the fringe phase, so it appears in $C$ only; the interface term that does move with the fringes could be
added to Eq.~\eqref{eq:mu} as a second cosine term and carried through the same derivation.

\subsection{Sensor}
The recorded value of capture $k$ is
\begin{equation}
I_k=\mathcal Q\!\left[\mathrm{clip}\big(\mu_k+n_k,\,0,\,I_{\max}\big)\right],\qquad n_k\sim\mathcal N\!\big(0,\ \sigma_r^2+g\,\mu_k\big),
\label{eq:obs}
\end{equation}
where $\sigma_r^2$ is the read-noise variance, $g$ converts signal into shot-noise variance (the Poisson--Gaussian
model~\cite{healey1994,foi2008}, with the Poisson part replaced by a Gaussian of the same variance), $I_{\max}$ is the saturation ceiling and $\mathcal Q$ is the analog-to-digital
converter. For a converter with step $\Delta$, the rounding error $q_k=\mathcal Q[v]-v$ lies in $[-\Delta/2,\Delta/2]$.
When the signal spans many converter levels, which is the case whenever $B\gg\Delta$, $q_k$ behaves as a uniform variable
independent of the signal~\cite{widrow1996}, with
\begin{equation}
\mathbb E[q_k]=0,\qquad \mathrm{Var}(q_k)=\frac{\Delta^2}{12}.\label{eq:quant}
\end{equation}
Under the same conditions the rounding error is uncorrelated with the sensor noise~\cite{widrow1996}, so the total per-capture variance is
\begin{equation}
\sigma_k^2=\underbrace{\sigma_r^2+g\,\mu_k}_{\text{sensor}}+\underbrace{\frac{\Delta^2}{12}}_{\text{quantization}} .
\label{eq:sigma}
\end{equation}
In ordinary operation the sensor term dominates. When sensor noise is negligible, $\sigma_k^2\to\Delta^2/12$ and the
acquisition is \emph{quantization-limited}: its error then falls to a floor set by the converter.

\subsection{Phase estimator}
The standard $N$-step estimator is
\begin{equation}
S=-\sum_k I_k\sin\delta_k,\qquad K=\sum_k I_k\cos\delta_k,\qquad \hat\phi=\operatorname{atan2}(S,K),\label{eq:est}
\end{equation}
and its error is $\varepsilon=\operatorname{wrap}(\hat\phi-\phi)$, wrapped into $(-\pi,\pi]$.
Without noise, $S=\tfrac N2B\sin\phi$ and $K=\tfrac N2B\cos\phi$, because the shifted sines and cosines each sum to zero and
remove $C$ (Appendix~\ref{app:sums}). The estimator is therefore exact in the absence of noise, rounding and clipping, and
every error it makes comes from those three sources.

\section{Fisher information and the Cram\'er--Rao bound}\label{sec:fisher}

For an observation model $p(I\mid\phi,\theta)$ with nuisance conditions $\theta$, the Fisher information about $\phi$ is
\begin{equation}
\mathcal I_\phi=\mathbb E\!\left[\Big(\frac{\partial}{\partial\phi}\log p(I\mid\phi,\theta)\Big)^2\right],
\qquad \mathrm{Var}(\hat\phi)\ge\frac{1}{\mathcal I_\phi}\label{eq:crb}
\end{equation}
for any unbiased estimator $\hat\phi$~\cite{kay1993}. The $N$ captures are independent given $\phi$, so
$\mathcal I_\phi=\sum_k\mathcal I_k$. Equation~\eqref{eq:crb} treats $C$ and $B$ as known; Section~\ref{sec:nuisance}
shows when this matters.

\subsection{Constant noise}
If $\sigma_k^2=\sigma^2$ for all $k$, each capture contributes $\mathcal I_k=(\partial\mu_k/\partial\phi)^2/\sigma^2
=B^2\sin^2(\phi+\delta_k)/\sigma^2$. For $N\ge3$ equally spaced shifts, $\sum_k\sin^2(\phi+\delta_k)=N/2$ for every $\phi$
(Appendix~\ref{app:sums}), so
\begin{equation}
\mathcal I_\phi=\frac{NB^2}{2\sigma^2},\qquad \mathrm{Var}(\hat\phi)\ge\frac{2\sigma^2}{NB^2}.\label{eq:classic}
\end{equation}
This is the classical result. In terms of the fringe signal-to-noise ratio
$\rho=\sqrt{N/2}\,B/\sigma$, it reads $\mathrm{Var}(\hat\phi)\ge1/\rho^2$.

\subsection{Signal-dependent noise}
With $\sigma_k^2=\sigma_r^2+g\mu_k+\Delta^2/12$, both the mean and the variance of capture $k$ depend on $\phi$. For a
Gaussian observation whose mean and variance both depend on the parameter~\cite{kay1993},
\begin{equation}
\mathcal I_k=\frac{(\mu_k')^2}{\sigma_k^2}+\frac12\frac{\big[(\sigma_k^2)'\big]^2}{\sigma_k^4}.
\end{equation}
Here $\mu_k'=-B\sin(\phi+\delta_k)$ and $(\sigma_k^2)'=g\,\mu_k'$, so
\begin{equation}
\mathcal I_k=B^2\sin^2(\phi+\delta_k)\left[\frac1{\sigma_k^2}+\frac{g^2}{2\sigma_k^4}\right].\label{eq:Ik}
\end{equation}
The second term is the information carried by the variance itself, which now follows the fringe. Replacing $\sigma_k^2$ by
its mean $\bar\sigma^2=\sigma_r^2+gC+\Delta^2/12$ over the $N$ captures, which is accurate when the swing of the variance across the steps is small, $gB\ll\bar\sigma^2$, gives
\begin{equation}
\mathcal I_\phi\approx\frac{NB^2}{2\bar\sigma^2}+\frac{Ng^2B^2}{4\bar\sigma^4}.\label{eq:shot}
\end{equation}

\subsection{Unknown background and amplitude}\label{sec:nuisance}
When $C$ and $B$ are estimated together with $\phi$, the bound on $\mathrm{Var}(\hat\phi)$ is the $(\phi,\phi)$ entry of
the inverse of the $3\times3$ Fisher matrix for $(\phi,B,C)$, which is never smaller than
$1/\mathcal I_\phi$~\cite{kay1993}. Appendix~\ref{app:nuisance} shows that the three parameters decouple when the noise
is the same in every step, so the two bounds then coincide, and that the coupling comes only from the swing of the noise
across the steps. It is small under the condition $gB\ll\bar\sigma^2$ used below: in the noisy simulations of
Section~\ref{sec:sim} it changes the bound by less than $0.05\%$. It need not be small when shot noise dominates and the
modulation is high: for $\sigma_r=1$~DN, $g=1$, $C=1000$~DN and $B=800$~DN it raises the variance bound by about $16\%$
on average over $\phi$, and the full matrix should then be used.

\subsection{Saturation as censoring}
A clipped sample does not report its value; it only reports that the value was at least $I_{\max}$. This is right-censoring.
Let
\begin{equation}
z_k=\frac{I_{\max}-\mu_k}{\sigma_k}
\end{equation}
be the distance from the noise-free level to the ceiling in units of the noise. With $\psi$ and $\Phi$ the standard normal
density and distribution function (we write $\psi$ to avoid confusion with the phase), the Fisher information about the
mean of a Gaussian observation right-censored at $I_{\max}$, the setting of the Tobit model~\cite{tobin1958,amemiya1973}, is $\kappa(z_k)/\sigma_k^2$, with
\begin{equation}
\kappa(z)=\Phi(z)-z\,\psi(z)+\frac{\psi(z)^2}{1-\Phi(z)} .\label{eq:kappa}
\end{equation}
The derivation is given in Appendix~\ref{app:kappa}. For finite $z$, $\kappa$ lies in $(0,1)$: the censored value is a function of the
uncensored one, so it cannot carry more information about $\mu_k$. It tends to $1$ as $z\to\infty$,
recovering the uncensored case, and falls toward $0$ as the noise-free level passes the ceiling. Applying it to the
mean-shift term, and neglecting the variance term of Eq.~\eqref{eq:Ik} for censored samples (an approximation that is
exact when $g=0$),
\begin{equation}
\mathcal I_k=\frac{B^2\sin^2(\phi+\delta_k)}{\sigma_k^2}\,\kappa(z_k).\label{eq:Ikcens}
\end{equation}

\subsection{Combined bound}
Collecting the three effects, multiplying both terms of Eq.~\eqref{eq:Ik} by the censoring factor (which reduces to
Eq.~\eqref{eq:Ikcens} when $g=0$), and writing
\begin{equation}
\bar\kappa=\frac2N\sum_k\sin^2(\phi+\delta_k)\,\kappa(z_k)\label{eq:kbar}
\end{equation}
for the mean of $\kappa(z_k)$ weighted by each step's share of the information, so that $\bar\kappa=1$ without
saturation, we obtain the approximation
\begin{equation}
\mathrm{Var}(\hat\phi)\gtrsim\frac{2\,\bar\sigma_{\rm eff}^2}{N B^2\,\bar\kappa},\qquad
\bar\sigma_{\rm eff}^2=\left[\frac{1}{\bar\sigma^2}+\frac{g^2}{2\bar\sigma^4}\right]^{-1}.\label{eq:unified}
\end{equation}
Substituting Eq.~\eqref{eq:B} shows how the scene enters:
\begin{equation}
\mathrm{Var}(\hat\phi)\gtrsim\frac{2\,\bar\sigma_{\rm eff}^2}{N\,R_b^2P^2m^2H(\Omega)^2\,\bar\kappa}.\label{eq:scene}
\end{equation}
The body reflectance and the projector light appear only as the product $R_bP$ in the signal. The interface reflectance
$R_s$ appears only inside $\bar\sigma^2$ (through $gC$) and inside $\bar\kappa$ (through $\mu_k$, which sets how close a
pixel is to the ceiling). The weighting in Eq.~\eqref{eq:kbar} means that a sample clipped near the crest of the
fringe, where $\sin^2(\phi+\delta_k)$ is small, costs little information. Equation~\eqref{eq:crb} remains the general
definition and Eq.~\eqref{eq:unified} a closed-form approximation of it; its approximations are collected in
Section~\ref{sec:limits}.

\subsection{From phase to depth}
If triangulation maps phase to depth through $d=d(\phi)$, the delta method gives
\begin{equation}
\sigma_d^2\approx\Big(\frac{\partial d}{\partial\phi}\Big)^2\sigma_\phi^2,\qquad
\sigma_d^2\ge\Big(\frac{\partial d}{\partial\phi}\Big)^2\frac1{\mathcal I_\phi},
\end{equation}
so every statement below about phase carries over to depth through a geometric factor that does not depend on the noise.

\section{Consequences}\label{sec:consequences}

\begin{proposition}[Quantization floor]\label{prop:floor}
Suppose sensor noise is absent ($\sigma_r=g=0$), no sample is clipped, and the rounding errors $q_k$ are independent,
zero-mean and of variance $\Delta^2/12$ (Eq.~\eqref{eq:quant}). Then, to first order in $q_k/B$, the error of the estimator
of Eq.~\eqref{eq:est} has variance
\begin{equation}
\mathrm{Var}(\varepsilon)=\frac{\Delta^2}{6NB^2},
\end{equation}
which equals the bound of Eq.~\eqref{eq:classic} with $\sigma^2=\Delta^2/12$. It depends on the fringe amplitude $B$ and
the converter step $\Delta$ and not on the background level $C$.
\end{proposition}
\begin{proof}
Write $I_k=\mu_k+q_k$. By Appendix~\ref{app:sums}, $S=\tfrac N2B\sin\phi+\epsilon_S$ and $K=\tfrac N2B\cos\phi+\epsilon_K$ with
$\epsilon_S=-\sum_kq_k\sin\delta_k$ and $\epsilon_K=\sum_kq_k\cos\delta_k$; $C$ has cancelled. Linearizing $\operatorname{atan2}$ about the
noise-free point,
\[
\varepsilon\approx\frac{2}{NB}\,(\epsilon_S\cos\phi-\epsilon_K\sin\phi)=-\frac{2}{NB}\sum_k q_k\sin(\phi+\delta_k).
\]
With independent $q_k$ of variance $\Delta^2/12$ and $\sum_k\sin^2(\phi+\delta_k)=N/2$,
\[
\mathrm{Var}(\varepsilon)=\frac{4}{N^2B^2}\cdot\frac{\Delta^2}{12}\cdot\frac N2=\frac{\Delta^2}{6NB^2}.
\qedhere
\]
\end{proof}
Zhao and Surrel analysed quantization error for general phase-stepping algorithms~\cite{zhao1997};
Proposition~\ref{prop:floor} is the case we need, stated for the $N$-step estimator so that it can be compared with the
bound. The proof uses only the mean and variance of $q_k$, not a Gaussian model of rounding. Without sensor noise the
rounding of a given pixel is a fixed function of its intensities, so the variance describes the population of pixels,
whose phases spread across the fringe period, not repeated captures of one pixel. For an 8-bit converter, $\Delta=1$~DN, and a fringe amplitude of $B=60$~DN with
$N=3$ gives a floor of about $0.06\%$ of a fringe period (Appendix~\ref{app:floor}). A noise-free simulation that reports
zero phase error has not modelled the converter.

\begin{proposition}[Interface reflection in the quantization-limited regime]\label{prop:Rs}
Under the model of Eqs.~\eqref{eq:C}--\eqref{eq:B}, interface reflection that does not follow the fringes changes $C$ and
leaves $B$ unchanged. In the quantization-limited regime, as long as it does not drive samples into the ceiling, it
therefore does not change the error variance of Proposition~\ref{prop:floor}.
\end{proposition}
\begin{proof}
$R_s$ appears only in $C$, and by Proposition~\ref{prop:floor} the error variance in this regime does not depend on
$C$. The condition $B\gg\Delta$ under which Eq.~\eqref{eq:quant} holds involves $B$ only.
\end{proof}
With sensor noise the situation is different: a larger $C$ raises the shot-noise term $gC$ in $\bar\sigma^2$, so a strong
specular background does reduce the information, even though it carries no fringes. Proposition~\ref{prop:Rs} also has
a limit on the other side: once the extra background pushes a pixel close to the ceiling, $\kappa$ drops and the bound
grows.

\begin{remark}[The bound is asymptotic]\label{rem:asym}
The Cram\'er--Rao bound is a statement about locally unbiased estimators, and the $\operatorname{atan2}$ estimator of
Eq.~\eqref{eq:est} attains it only as the signal-to-noise ratio grows. With Gaussian noise of constant variance and no clipping, $(K,S)$ is a round Gaussian cloud
around $\tfrac N2B(\cos\phi,\sin\phi)$, and the error $\theta=\hat\phi-\phi$ has the exact
density~\cite{rice1944,rathjen1995}
\begin{equation}
f(\theta;\rho)=\frac{e^{-\rho^2/2}}{2\pi}+\frac{\rho\cos\theta}{\sqrt{2\pi}}\,e^{-\rho^2\sin^2\theta/2}\,\Phi(\rho\cos\theta),
\qquad V(\rho)=\int_{-\pi}^{\pi}\theta^2f(\theta;\rho)\,d\theta .\label{eq:rice}
\end{equation}
$V(\rho)\to1/\rho^2$ as $\rho\to\infty$, and $V(\rho)>1/\rho^2$ at moderate $\rho$. As $\rho\to0$ the phase becomes
uniform, with standard deviation $\pi/\sqrt3$ ($28.9\%$ of a fringe period), while the bound grows without limit; the
estimator is then biased on the circle and the bound does not apply. The bound should therefore be expected to
under-predict the error of the three-step estimator at a per-sample SNR of a few units and to be met at high SNR, and
$V(\rho)$ gives the error over the whole range.
\end{remark}

\begin{remark}[When not to use $\kappa$]\label{rem:kappa}
Equation~\eqref{eq:kappa} is derived for Gaussian censoring. If sensor noise is absent, $\sigma_k=\Delta/\sqrt{12}$ and the
recorded value of a clipped pixel is deterministic. The Fisher information of such a sample is zero, and the bound is
undefined. The censoring correction should be applied only where sensor noise is present; in a
noise-free acquisition, clipped pixels should be reported separately.
\end{remark}

\section{Simulation results}\label{sec:sim}

We include only a basic check that the predictions of Section~\ref{sec:consequences} hold when the assumptions of the model
are met by construction.

\begin{figure}[!htb]
\centering
\begin{subfigure}[t]{0.32\linewidth}
\centering
\includegraphics[width=\linewidth]{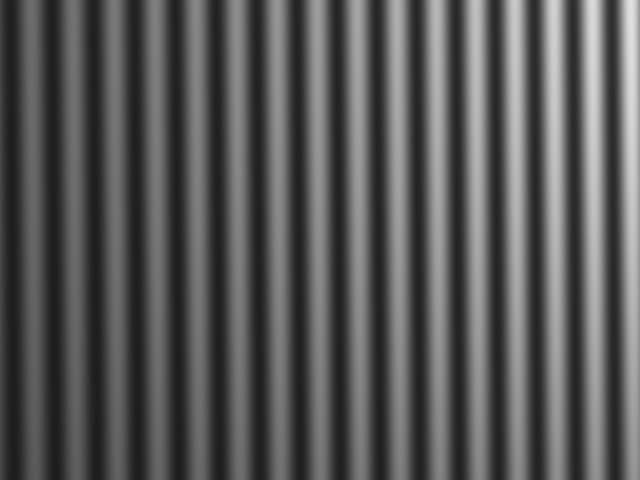}
\caption{plane, noise off}\label{fig:cond1}
\end{subfigure}\hfill
\begin{subfigure}[t]{0.32\linewidth}
\centering
\includegraphics[width=\linewidth]{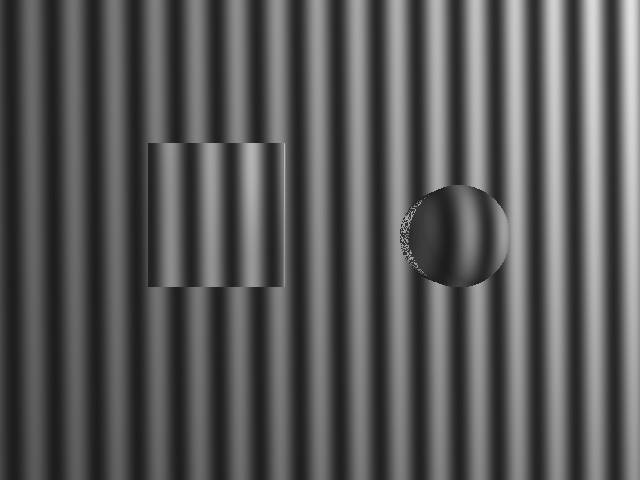}
\caption{plane, tile, sphere, noise off}\label{fig:cond2}
\end{subfigure}\hfill
\begin{subfigure}[t]{0.32\linewidth}
\centering
\includegraphics[width=\linewidth]{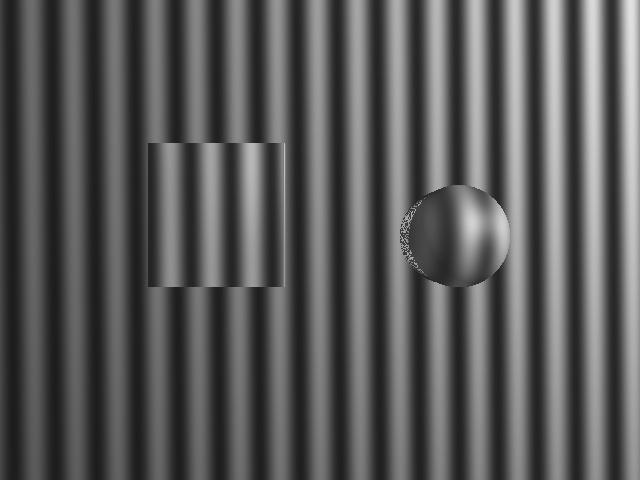}
\caption{$+$ interface reflection, noise off}\label{fig:cond3}
\end{subfigure}

\vspace{0.6em}
\begin{subfigure}[t]{0.32\linewidth}
\centering
\includegraphics[width=\linewidth]{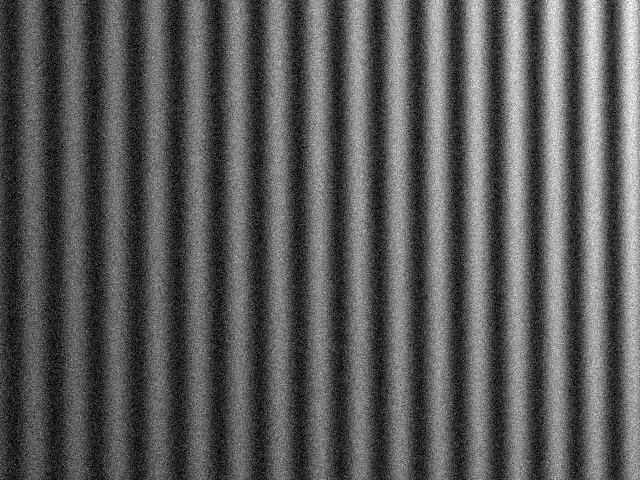}
\caption{plane, noise on}\label{fig:cond4}
\end{subfigure}\hfill
\begin{subfigure}[t]{0.32\linewidth}
\centering
\includegraphics[width=\linewidth]{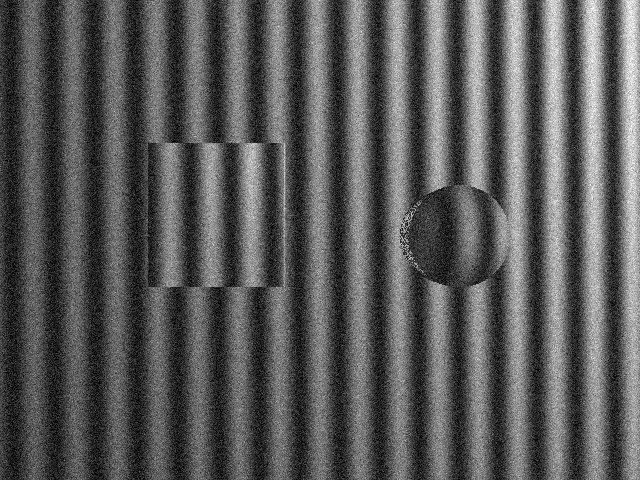}
\caption{plane, tile, sphere, noise on}\label{fig:cond5}
\end{subfigure}\hfill
\begin{subfigure}[t]{0.32\linewidth}
\centering
\includegraphics[width=\linewidth]{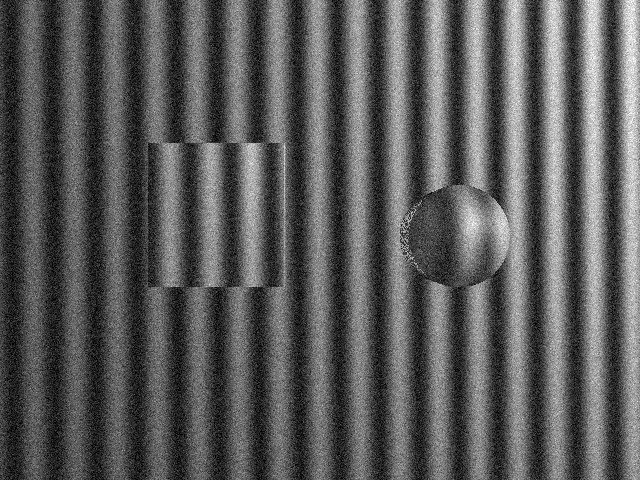}
\caption{$+$ interface reflection, noise on}\label{fig:cond6}
\end{subfigure}
\caption{The first capture $I_0$ in each of the six test cases. Top row: no sensor noise (quantization only).
Bottom row: read and shot noise added. Columns add one effect at a time.}
\label{fig:conditions}
\end{figure}

\paragraph{Set-up.}
A simulated $640\times480$ camera views a backdrop plane, a raised square tile and a sphere, lit by a three-step fringe
projector ($N=3$, $m=H=0.9$) and an ambient term. Captures are generated from
Eqs.~\eqref{eq:mu}--\eqref{eq:obs} and quantized to 8 bits ($\Delta=1$~DN, $I_{\max}=255$). Where sensor noise is on,
$\sigma_r=18$~DN and $g=0.18$. Three scenes, each with and without sensor noise, add one effect at a time: the plane alone,
all three objects, and all three objects with interface reflection on the tile and sphere (Fig.~\ref{fig:conditions}).
The three phase-shifted captures of one case are shown in Fig.~\ref{fig:captures} and further details are given in
Appendix~\ref{app:sim}.

\paragraph{Measurement.}
The predicted error at each pixel is the bound $1/\mathcal I_\phi$, with $\mathcal I_\phi$ the sum of
Eq.~\eqref{eq:Ik} over the three steps and $\kappa(z_k)$ applied to each step, evaluated from the simulated $C$, $B$, $\phi$
and noise parameters; nothing is fitted to the simulated error. The measured error is the root mean square of $\varepsilon$, over the pixels and, with
sensor noise, over repeated noise draws. Both are reported over the whole image, in percent of one fringe period,
$100\,\varepsilon_{\rm rms}/2\pi$.

\begin{table}[!htb]
\centering
\caption{Root-mean-square phase error over the image, in percent of one fringe period: measured, predicted by the
bound, and predicted by the finite-SNR variance $V(\rho)$ of Eq.~\eqref{eq:rice}, each with the ratio of measured to
predicted.}
\label{tab:results}
\begin{tabular}{llccccc}
\toprule
sensor noise & scene & measured & bound & ratio & $V(\rho)$ & ratio\\
\midrule
off & plane & 0.0764 & 0.0764 & 0.999 & 0.0764 & 0.999\\
off & plane, tile, sphere & 0.0789 & 0.0794 & 0.993 & 0.0794 & 0.993\\
off & $+$ interface reflection & 0.0793 & 0.0795 & 0.997 & 0.0795 & 0.997\\
\midrule
on & plane & 5.358 & 4.879 & 1.098 & 5.359 & 1.000\\
on & plane, tile, sphere & 5.595 & 5.071 & 1.103 & 5.591 & 1.001\\
on & $+$ interface reflection & 5.581 & 5.060 & 1.103 & 5.575 & 1.001\\
\bottomrule
\end{tabular}
\end{table}

\paragraph{Results.}
Without sensor noise the measured error agrees with the quantization floor of Proposition~\ref{prop:floor} to within
$1\%$ in all three scenes, and adding interface reflection changes it by $0.5\%$, as Proposition~\ref{prop:Rs} predicts.

With sensor noise the measured error is about $10\%$ above the bound, and the finite-SNR behaviour of
Remark~\ref{rem:asym} accounts for the whole gap. The fringe SNR $\rho$ of the pixels here lies between about $0.8$ and
$6$. Evaluating $V(\rho_i)$ of Eq.~\eqref{eq:rice} at each pixel, with $\rho_i=\mathcal I_\phi^{1/2}$ taken from the
bound, and averaging over the image reproduces the measured error to within $0.1\%$ in all three scenes (last two columns
of Table~\ref{tab:results}), although Eq.~\eqref{eq:rice} is exact only for constant noise. Two further checks agree.
Removing the ceiling and the floor does not close the gap, so it is not caused by clipped samples
(Appendix~\ref{app:sim}). With constant Gaussian noise, no clipping and $2\times10^6$ random phases, the measured-to-bound
ratio of the standard deviation is $1.038$, $1.008$, $1.001$ and $1.000$ at per-sample SNR $B/\sigma$ of $3.3$, $6.7$,
$16.7$ and $83$, matching $\rho\,V(\rho)^{1/2}$ to three decimals: the estimator reaches the bound as the SNR grows.

\section{Discussion}\label{sec:discussion}

Equation~\eqref{eq:scene} gives several design rules directly.

\paragraph{Exposure.} More projector light or exposure raises $B$ in proportion, lowering the bound as $1/B^2$ while read
noise dominates and as $1/B$ once shot noise dominates, since $\bar\sigma^2\approx gC$ then grows with exposure too. Once
the brightest samples approach $I_{\max}$, $\kappa$ falls and the trend reverses, so the best exposure is set by the
brightest pixels, not the average ones.

\paragraph{Bit depth.} In the quantization-limited regime the floor of Proposition~\ref{prop:floor} scales with
$\Delta$, so one extra bit halves the standard deviation of the phase. Once sensor noise dominates $\Delta^2/12$, extra
bits no longer help.

\paragraph{Glossy surfaces.} Fringe-free interface reflection is harmless in the quantization-limited regime
(Proposition~\ref{prop:Rs}). Otherwise it costs information through shot noise once $gC$ is comparable to $\sigma_r^2$,
and through $\kappa$ near saturation, so the harm done by a specular highlight comes mainly from its brightness.

\paragraph{Number of steps.} With all else fixed, both the bound of Eq.~\eqref{eq:unified} and the quantization floor
fall as $1/N$.

\section{Limitations}\label{sec:limits}

\begin{itemize}
\item \textbf{The test is a simulation.} It shares the observation model with the bound, so it confirms the derivation
 and its approximations; testing the model itself needs a bench measurement.
\item \textbf{Interface reflection is modelled as fringe-free.} When the projector's own interface reflection reaches the
 camera, interface reflection carries fringes and Proposition~\ref{prop:Rs} does not apply (Section~\ref{sec:model}
 notes how to extend the model).
\item \textbf{Global illumination is not modelled.} Interreflection and subsurface scattering bias the phase rather than
 adding noise~\cite{nayar2006,gupta2011}, and are outside the scope of a variance bound.
\item \textbf{Approximations in the closed form.} Equations~\eqref{eq:shot} and~\eqref{eq:unified} replace each
 capture's variance by its average and apply $\kappa$ to the variance term as well as the mean term; the bound treats $C$
 and $B$ as known (Section~\ref{sec:nuisance}); and the Fisher-information calculation treats rounding as Gaussian with
 variance $\Delta^2/12$ when it is in fact uniform. These are small when $gB\ll\bar\sigma^2$ and $B\gg\Delta$.
\item \textbf{The floor at zero is not censored.} The model censors at $I_{\max}$ but not at $0$, so it does not
 apply to pixels whose darkest sample reaches zero.
\item \textbf{Low SNR.} The bound under-predicts the error of the three-step estimator there (Remark~\ref{rem:asym}).
\end{itemize}

\section{Conclusion}\label{sec:conclusion}

We develop a reflection-aware Cramér–Rao bound for phase-shifted sinusoidal structured-light measurement that accounts for signal-dependent camera noise, quantization, sensor saturation, and the dichromatic reflection model. The analysis predicts a finite quantization-limited phase-error floor and shows that fringe-free interface reflection does not increase this floor unless saturation occurs. Simulations under the assumed observation model agree with the predicted quantization-limited error to within one percent. In the presence of sensor noise, the remaining difference between the bound and the measured error is explained by the finite-signal-to-noise-ratio behavior of the phase estimator.

\section*{Acknowledgments}
This work was conducted as part of the Qtairo Inc. Research Intern Program.

\begin{appendices}

\section{Sums over equally spaced shifts}\label{app:sums}
Let $N\ge3$ and $\delta_k=2\pi k/N$. Since $e^{4\pi i/N}\neq1$ is an $N$-th root of unity,
\[
\sum_k e^{2i(\phi+\delta_k)}=e^{2i\phi}\sum_k e^{4\pi ik/N}=0 .
\]
Taking real parts gives $\sum_k\cos2(\phi+\delta_k)=0$, and therefore
\[
\sum_k\sin^2(\phi+\delta_k)=\sum_k\tfrac12\big(1-\cos2(\phi+\delta_k)\big)=\frac N2 .
\]
The same argument with $e^{i\delta_k}$ gives $\sum_k\cos\delta_k=\sum_k\sin\delta_k=0$, which removes $C$ from $S$ and $K$
in Eq.~\eqref{eq:est}, and
\[
\sum_k\cos(\phi+\delta_k)\cos\delta_k=\frac N2\cos\phi,\qquad
-\sum_k\cos(\phi+\delta_k)\sin\delta_k=\frac N2\sin\phi .
\]

\section{Unknown background and amplitude}\label{app:nuisance}
Let $\theta=(\phi,B,C)$. Because $(\sigma_k^2)'=g\,\mu_k'$ for every parameter, each entry of the $3\times3$ Fisher
matrix has the form
\[
F_{ij}=\sum_k w_k\,\frac{\partial\mu_k}{\partial\theta_i}\frac{\partial\mu_k}{\partial\theta_j},\qquad
w_k=\frac1{\sigma_k^2}+\frac{g^2}{2\sigma_k^4},
\]
with $\partial\mu_k/\partial\phi=-B\sin(\phi+\delta_k)$, $\partial\mu_k/\partial B=\cos(\phi+\delta_k)$ and
$\partial\mu_k/\partial C=1$. These three are orthogonal over equally spaced shifts (Appendix~\ref{app:sums}), so when
$w_k$ is the same for every $k$, as with constant noise, $F$ is diagonal and $(F^{-1})_{\phi\phi}=1/\mathcal I_\phi$. The
off-diagonal entries, and with them the loss from not knowing $B$ and $C$, come only from the swing of $w_k$ across the
steps.

\section{The censoring efficiency \texorpdfstring{$\kappa(z)$}{kappa(z)}}\label{app:kappa}
Consider one capture and drop the index $k$: let $X\sim\mathcal N(\mu,\sigma^2)$ with $\mu=\mu_k$ and $\sigma=\sigma_k$, and
observe $Y=\min(X,I_{\max})$. Write $u=(X-\mu)/\sigma$ and $z=(I_{\max}-\mu)/\sigma$, which is $z_k$. The
log-likelihood of one observation is $\log\psi(u)-\log\sigma$ if $Y<I_{\max}$, and $\log\big(1-\Phi(z)\big)$ if $Y=I_{\max}$. The score
with respect to $\mu$ is therefore
\[
\frac{\partial\log p}{\partial\mu}=
\begin{cases}u/\sigma, & Y<I_{\max},\\[2pt] \lambda(z)/\sigma, & Y=I_{\max},\end{cases}
\qquad \lambda(z)=\frac{\psi(z)}{1-\Phi(z)} ,
\]
where $\lambda$ is the inverse Mills ratio. The Fisher information is the expected squared score,
\[
\mathcal I(\mu)=\frac1{\sigma^2}\Big[\int_{-\infty}^{z}u^2\psi(u)\,du+\big(1-\Phi(z)\big)\lambda(z)^2\Big]
=\frac1{\sigma^2}\Big[\Phi(z)-z\,\psi(z)+\frac{\psi(z)^2}{1-\Phi(z)}\Big],
\]
using $\int_{-\infty}^z u^2\psi(u)\,du=\Phi(z)-z\psi(z)$, which follows from integrating by parts with $\psi'(u)=-u\psi(u)$.
The bracket is $\kappa(z)$ of Eq.~\eqref{eq:kappa}. As $z\to\infty$ the bracket tends to $1$; as $z\to-\infty$ every term
tends to $0$.

\section{The quantization floor in numbers}\label{app:floor}
With $\Delta=1$~DN, $N=3$ and $B=60$~DN, Proposition~\ref{prop:floor} gives
\[
\mathrm{Var}(\varepsilon)=\frac{1}{6\cdot3\cdot3600}=1.54\times10^{-5}~\text{rad}^2,
\qquad \varepsilon_{\rm rms}=3.93\times10^{-3}~\text{rad},
\]
which is $100\times3.93\times10^{-3}/2\pi=0.063\%$ of a fringe period.

\section{Simulation details}\label{app:sim}
\begin{figure}[!htb]
\centering
\begin{subfigure}[t]{0.32\linewidth}
\centering
\includegraphics[width=\linewidth]{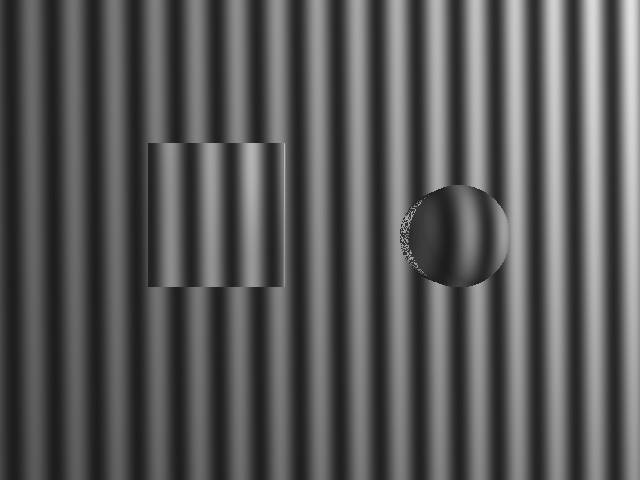}
\caption{$I_0$, $\delta_0=0$}\label{fig:cap0}
\end{subfigure}\hfill
\begin{subfigure}[t]{0.32\linewidth}
\centering
\includegraphics[width=\linewidth]{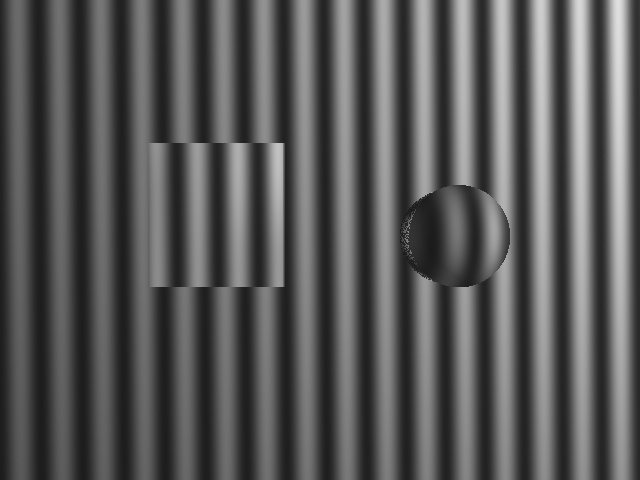}
\caption{$I_1$, $\delta_1=2\pi/3$}\label{fig:cap1}
\end{subfigure}\hfill
\begin{subfigure}[t]{0.32\linewidth}
\centering
\includegraphics[width=\linewidth]{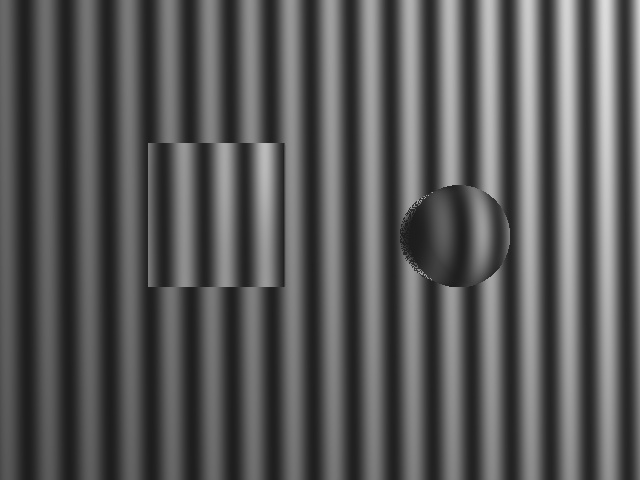}
\caption{$I_2$, $\delta_2=4\pi/3$}\label{fig:cap2}
\end{subfigure}
\caption{The three phase-shifted captures of the plane, tile and sphere scene without sensor noise, as passed to the estimator of
Eq.~\eqref{eq:est} (8-bit, shown on a common $0$--$255$ scale).}
\label{fig:captures}
\end{figure}

\paragraph{Clipping.} Without sensor noise no sample leaves the range $[0,255]$, so the check of
Proposition~\ref{prop:floor} is free of censoring. With sensor noise, noise occasionally pushes a sample past either end;
in the plane-only scene this happens at $5{,}080$ of the $307{,}200$ pixels, $5{,}005$ of them at $0$. Rerunning the
noisy cases with the ceiling and floor removed does not close the gap to the bound.

\paragraph{Sampling.} Each region of the image (plane, tile, sphere, highlight) is evaluated on all its pixels or on
$30{,}000$ pixels drawn at random, whichever is fewer. With sensor noise each pixel receives between $100$ and $2{,}135$
independent noise draws, so that every region has about $3\times10^6$ samples. Image-wide values weight each region by
its true pixel count.

\paragraph{Prediction.} In the noisy cases the predicted variance uses $\sigma_k^2=\sigma_r^2+g\mu_k$, leaving out the
$\Delta^2/12$ term of Eq.~\eqref{eq:sigma}; with $\sigma_r=18$~DN this term is below $0.03\%$ of $\sigma_k^2$. The
finite-SNR column of Table~\ref{tab:results} uses Eq.~\eqref{eq:rice} with $\rho_i=\mathcal I_\phi^{1/2}$ at each sampled
pixel, the same pixel weights, and no further input.

\paragraph{Reproduction.} The measured errors of Table~\ref{tab:results} were reproduced to within $0.7\%$ by an
independent re-demodulation of full-frame captures.
\end{appendices}

\bibliographystyle{unsrt}
\bibliography{references}

\end{document}